\documentclass[%
 reprint,
 amsmath,amssymb,
 aps,
 pra,
]{revtex4-2}

\usepackage{graphicx}
\usepackage{dcolumn}
\usepackage{bm}

\usepackage{amsthm}
\usepackage{hyperref}

\usepackage{xcolor}

\newcommand{\tra}[1]{\mathrm{Tr}\left(#1\right)} 
\newcommand{\dg}{\dagger} 
\newcommand{\mc}[1]{\mathcal{#1}} 
\newcommand{\mk}[1]{\mathfrak{#1}} 
\newcommand{\ms}[1]{\mathsf{#1}} 
\newcommand{\tx}[1]{\mathrm{#1}} 
\newcommand{\then}{\Rightarrow} 
\newcommand{\ra}{\rightarrow} 
\newcommand{\lra}{\leftrightarrow} 
\newcommand{\pd}{\partial} 

\newtheorem{theorem}{Theorem}

\newtheorem{definition}{Definition}

\begin{document}

\preprint{APS/123-QED}

\title{Time-optimal unital dynamics for a single qubit}

\author{Alfonso Fernández de Bobadilla}
 \affiliation{Faculty of Physics, Astronomy and Applied Computer Science, Jagiellonian University, ul. \L ojasiewicza 11, 30-348 Kraków, Poland.}

\date{\today}

\begin{abstract}
We derive exact time-optimal state-conversion strategies for a single qubit under unital Lindblad dynamics bounded by a resource norm that separately weights Hamiltonian and dissipative contributions. The minimum conversion time becomes an asymmetric quasi-distance on the Bloch ball 
-- as expected from the inherent irreversibility of dissipative dynamics -- with an underlying Finsler metric. The time optimal conversion strategies are found to be implementable with suitable time-dependent Hamiltonians and a single jump mode. Depending on the position of the target, a partition of the Bloch ball into purely dissipative-reachable, mixed-reachable, Hamiltonian-reachable and non-reachable regions is observed. We obtain the minimum conversion times in each case, and quantify the optimal Hamiltonian and dissipative resource cost of unit-time conversions.
\end{abstract}

\maketitle


\section{Introduction}\label{sec: intro}

The time- or resource-efficient control of open systems is a central requirement for quantum technologies. Advances in the field of dissipative quantum control allow to exploit the characteristics of the -- often inevitable -- environment to drive the system towards a desired target state \cite{poyatos1996quantum,verstraete2009quantum,Romano2014,albertini2015minimum,harrington2022engineered}. An important class of open dynamics is that of unital Lindblad dissipation, which have the maximally mixed state as a steady state, arising naturally in the infinite-temperature limit of detailed-balance thermalization \cite{davies}. The controllability of these dynamics has been considered in \cite{unital1,unital2,unital3,unital4} among others. Given that qubit states lie at the basis of most quantum technologies, it is relevant to characterize which are the fastest and most resource-efficient unital qubit dynamics.

\

Under dissipative dynamics, the contribution of the environment to the driving of the system must also be considered as a resource. To this end, in this paper we consider a ``generalized resource measure'' expressed as a norm on the Lindblad generators, which captures both Hamiltonian and dissipative contributions. Then, with a finite amount of resources, an initial state $\rho$ cannot be converted into a target $\sigma$ in a time smaller that a certain minimum $T(\rho,\sigma)$. In this sense, the approach is close in spirit to Quantum Speed Limits \cite{Mandelstam1991,Margolus1998,deffner2013energy,Taddei2013,DelCampo2013,deffner2013open,GQSLmondal2016quantum,GQSLPires,deffner2017quantum,Horendal2026} and the quantum brachistochrone literature \cite{Carlini2006,Carlini2008,Wang2015,koike2022quantum}. However, in our framework it is the dynamics itself that is assigned a state-independent ``cost'', in contrast with the state-dependent dynamical parameters often employed in the former. This allows to mathematically characterize the minimum-time function $T(\rho,\sigma)$ as an asymmetric distance with an underlying Finsler metric.

\

From a methodological point of view, this work falls within the larger trend of geometric speed limits \cite{Taddei2013,DelCampo2013,GQSLmondal2016quantum,GQSLPires}. The main difference lies in that works as \cite{Taddei2013,GQSLmondal2016quantum,GQSLPires} start by choosing some information-theoretic Riemannian metric, and then derive speed limits reflecting a tradeoff between time and some dynamical quantity ultimately depending on the selected metric. In this work we proceed inversely, first selecting a physically motivated dynamical quantity -- namely a norm on the generators -- which is interpreted as a resource, and later extracting the geometry corresponding to the exact minimum reachability times when this resource is limited. The fact that the natural time-geometry induced by Lindblad dynamics is Finslerian (asymmetric) -- rather than Riemannian -- is expected from the irreversibility of open dynamics, and highlights the utility of Finsler geometry as a valuable tool for Quantum Information and the theory of quantum control, as works like \cite{Russell2014PRA,AguilarGutierrez2024,Acevedo2026} also demonstrate.

\

Our main results provide an exact solution of this time-optimal control problem for unital qubit dynamics. First, we characterize the smallest unital generator that moves a given qubit state with a prescribed instantaneous velocity. Depending on the orientation of the velocity relative to a threshold angle, the optimal generator is purely Hamiltonian, purely dissipative, or a mixture of both. Second, we derive the exact Finsler metric on the Bloch ball induced by the resource constraint. Third, we obtain its geodesics -- corresponding to time-optimal evolutions under finite resources --  and the quasi-distance $T(\rho,\sigma)$ that gives the minimum reachability times. The generators implementing the time-optimal conversion strategies are exactly characterized -- consisting on a suitable time-dependent Hamiltonian and a single jump mode -- and we observe that the Bloch ball partitions into Hamiltonian-reachable, purely dissipative-reachable, mixed-reachable and non-reachable regions. Finally, we quantify the amount of Hamiltonian and dissipative resources needed for unit-time conversions, and illustrate how they depend on the initial and target states.

\

The paper is organized as follows. In Section~\ref{sec:prelims}, we briefly introduce the necessary details about Lindblad dynamics, the generalized resource measure, and the time quasi-distance. In Section~\ref{sec: unital}, the optimal unital convertibility strategies are provided, as well as the assessment of the resource costs of such operations. We conclude in Section~\ref{sec:conclus}, where directions for future work are outlined.

\section{Setting and definitions}\label{sec:prelims}

\subsection{Lindblad dynamics}

In contrast with the unitary dynamics of isolated systems, 
a quantum system that interacts with its environment in a non-negligible way evolves under more general completely positive, trace-preserving (CPTP) maps. A remarkable case -- pervasive in phenomenological descriptions of Quantum Optics and Condensed Matter among other fields -- is that of Lindblad dynamics, which describes the generic evolution of a system weakly coupled to a memoryless environment. This dynamics admit a description through a time-local master equation dictated by a generator with a precise form, first characterized in the seminal papers \cite{Gorini1976,Lindblad1976}.

\begin{definition}[Lindblad dynamics]
    A quantum system is said to be undergoing Lindblad evolution iff in its time development satisfies the master equation,
    \begin{eqnarray}
        \frac{d\rho}{dt} = \mc{L}(\rho) = \mc{L}_H(\rho) + \mc{L}_K(\rho),
    \end{eqnarray}
    where the Lindblad generator $\mc{L}$ splits into a standard hamiltonian contribution, $\mc{L}_H(\rho)=-i[H,\rho]$, and a dissipative piece, $\mc{L}_K$. This must have the form
    \begin{align}
        \mc{L}_K(\rho) = \sum_{i,j=1}^{N^2-1}\!K_{ij}\!\left(F_i  \rho  F_j - \frac{1}{2}\{F_j F_i, \rho \}\right),
    \end{align}
    such that, when expanded on a basis of Gell-Mann matrices $\{F_i\}_{i=1}^{N^2-1}$ (for the qubit, the Pauli matrices scaled by $\frac{1}{\sqrt{2}}$), the coefficients ${K}_{ij}$ form a positive semi-definite matrix, known as Kossakowski matrix.
\end{definition}

More concretely, we speak of \textit{time-homogeneous Lindblad dynamics} when $\mc{L}$ is time independent. Then, the formal solution to the master equation is
\begin{equation}
    \rho(t) = e^{t\mc{L}}\rho(0).
\end{equation}
On the other hand, if the generator depends on time (ensuring that the Kossakowski matrix stays positive semi-definite at all times) we say that the system undergoes \textit{time-inhomogeneous Lindblad dynamics}, and its time development formally reads
\begin{equation}
    \rho(t) = \mc{T} e^{\int_0^t \mc{L}_s ds}\rho(0),
\end{equation}
where $\mc{T}$ is the time-ordering symbol.

Another feature of Lindblad dynamics is the display of \textit{steady states} or steady subspaces, attractive fixed points to which the evolution asymptotically converges, constituting a hallmark of its irreversible character. In particular, we say that some Lindblad generator is \textit{unital} when the maximally random state $\omega = \mathbb{I}/N$ is a steady state of the evolution. For example, when conditions such as detailed balance are met, the steady state of the dynamics corresponds to the thermal equilibrium state $\rho_\beta=e^{-\beta H}/\tx{Tr}(e^{-\beta H})$, so in this context unitality is observed in the infinite-temperature limit. In the case of Lindblad dynamics for a single qubit, unitality requires
\begin{eqnarray}
    \mc{L}(\omega) = 0 \iff \sum_{i,j=1}^{3}\!K_{ij}[F_i,F_j] = 0 \iff K=K^T,
\end{eqnarray}
that is, the Kossakowski matrix should be real-symmetric on the Pauli basis.

\subsection{The time-resource trade-off}





In this work we will be broadly concerned with the question of how far can our system (a single qubit) go under bounded unital dynamics during some time $t$. In the case of closed systems, it is clear that evolution cannot unfold arbitrarily fast under bounded Hamiltonians, i.e. with restricted ``energetic resources''. An open quantum system, however, is not only driven by its own Hamiltonian, but also by its interaction with the environment, so both contributions must be taken into account. To that end, we consider a class of ``generalized resource measures'' that quantify the strength of a particular dissipative dynamics in a state-independent way, expressible through the following family of norms on the Lindblad generator
\begin{equation}\label{eq: resource_norm}
    \| \mc{L}\|_\alpha := \frac{1}{\alpha}\tra{|H|} + \frac{1}{1-\alpha}\tra{K}, ~\tx{ for } ~\alpha \in (0,1).
\end{equation}
These operational resources are formed as the combination of a first term, quantifying the Hamiltonian contribution as the energy gap between the ground an excited levels (taken in the traceless gauge $\tra{H}=0$), and a second term, measuring the strength of the dissipative piece as the sum of the decay rates. The relative importance of these terms for the overall cost of the dynamics can be tuned through the adimensional $\alpha\in(0,1)$. 
With $\alpha$ sufficiently close to $0$, hamiltonian dynamics appear arbitrarily ``expensive'' in the light of the operational resource, while situations in which dissipation is comparatively harder to access will be better described  with choices of $\alpha$ close to 1. 

\

In this setting, the question of what is the minimum time to transform a qubit state $\rho$ into $\sigma$ via bounded unital dynamics -- what we may call the \textit{unit-norm, time-optimization problem} -- is well posed.

\begin{definition}[Minimum-time function]
    The \textit{minimum-time function} $T(\rho,\sigma)$ between qubit states $\rho,\sigma\in\Omega_{3}$, is the smallest time to go from the former to the latter via (possibly time-inhomogeneous) unital Lindblad dynamics bounded in the resource $\|\cdot\|_\alpha$,
    \begin{align}\label{eq: T_min_time}
        T(\rho,\sigma) := \inf_{\substack{\mc{L}_s \tx{ \, unital}\\\|\mc{L}_s\|_\alpha\leq 1 \ \forall s \in [0,t]}} \!\!\!\!\!\!\!\! t ~\tx{ s.t. } ~\sigma = \mc{T}e^{\int_0^tds\mc{L}_s}\rho,
    \end{align}
    and $T(\rho,\sigma):=\infty$ if no such dynamics exists.
\end{definition}
This confirms the interpretation of the length of a curve measured by $F$ as the minimum time to travel it with allowed ($\|\mc{L}_s\|\leq 1$) dynamics. Note that the definition straightforwardly generalizes to systems of arbitrary dimension, evolving under non-unital Lindbladians, and bounded in generalized resources possibly different than \eqref{eq: resource_norm}. Also, it is easy to see that if $\bar{\mc{L}}_s$ is a solution of the former minimization, joining $\rho,\sigma$ in time $T$, then $\mc{L}_s:=T\bar{\mc{L}}_{Ts}$ is solution of the ``dual'' question of minimizing the resources spent to perform the conversion task in unit time -- the \textit{unit-time, resource-optimization problem} -- with the minimal-time function giving now the smallest amount of resources needed to accomplish the task:
\begin{equation}
    T(\rho,\sigma) = \inf_{\mc{L}_s \ \tx{unital}} \langle\|\mc{L}_s\|\rangle ~\tx{ s.t. } ~\sigma = \mc{T}e^{\int_0^1 \mc{L}_sds}\rho.
\end{equation}
where $\langle \, \cdot \, \rangle$ denotes time-average. Furthermore, if the optimal generator connecting $\rho,\sigma$ in unit time decomposes as $\mc{L}_s=\mc{L}_{H_s} + \mc{L}_{K_s}$, one may separately quantify the amounts of ``hamiltonian resources'' and ``dissipative resources'' spent in the process through the time averages
\begin{align}
    \ms{Ham} &:= \langle \|\mc{L}_{H_s}\| \rangle = \!\int_0^{1}\!\!\|\mc{L}_{H_s}\| ds = \!\int_0^{1}\!\frac{1}{\alpha}\tra{|H_s|} ds\\
    \ms{Diss} &:= \langle \|\mc{L}_{K_s}\| \rangle = \!\int_0^{1}\!\!\|\mc{L}_{K_s}\| ds = \!\int_0^{1} \!\!\frac{1}{1-\alpha}\tra{K_s} ds
\end{align}

\subsection{Irreversible dynamics and asymmetry of~$T(\rho,\sigma)$}\label{sec: Finsler}

If the above definitions are considered in the context of purely Hamiltonian dynamics, the minimum-time function turns out to be \textit{symmetric} on $\rho \lra \sigma$. This is to be expected, since if the Hamiltonian $H$ converts $\rho$ into $\sigma$ in an optimal way, its time-reversal $-H$ optimally converts $\sigma$ into $\rho$ and still constitutes and admissible dynamics (as it is itself a Hamiltonian and $\|H\| = \|-H\|$). However, in the fundamentally irreversible setting of dissipative dynamics, this is no longer the case. In general the time-reversal of an admissible evolution is not given by a Lindbladian, and thus $T(\rho,\sigma) \neq T(\sigma,\rho)$. In fact, it can be proved that it is an asymmetric quasi-distance (obeying the axioms of a mathematical distance except for the symmetry requirement \cite{quasimetric}), with an underlying metric of the Finsler \cite{Finsler1918} type.

\begin{theorem}[Time quasi-distance]\label{th: Finsler_time_metric} The minimum-time function $T(\cdot,\cdot)$, as defined in \eqref{eq: T_min_time}, is the geodesic quasi-distance induced by the $C^0$-Finsler metric 
$F(\rho,v) := \inf_{\substack{\mc{L} \ \tx{unital}\\ \mc{L}(\rho) = v}}\|\mc{L}\|_\alpha$:
\begin{equation}
\label{eq:min_rollo}
    T(\rho,\sigma) = \inf_{\substack{\gamma \ \tx{s.t.}\\ \gamma(0)=\rho \\ \gamma(1) = \sigma}} L[\gamma],
\end{equation}
where $L[\gamma] = \int_0^1F(\gamma(s),\dot\gamma(s))\, ds$ is its corresponding length functional.
\end{theorem}

\noindent The proof of the Theorem is provided in \cite{}, where the classical analogue of the question was addressed (namely, the finite-time evolution of probability vectors under bounded Kolmogorov dynamics), but generalizes to the non-commutative quantum setting straightforwardly. For completeness, a proof sketch is included in Appendix \ref{pr: Finsler_time_metric}.

\

Hence, in a situation of limited resources, representable as $\|\mc{L}\| \leq 1$, one may follow the steps described above -- find $F(\rho,v) := \inf_{\substack{\mc{L}(\rho) = v}}\|\mc{L}\|$ and solve for its geodesics -- to extract the time-optimal evolutions on the quantum state space. This program is, in general, difficult to carry on. As we shall see, the exact characterization of the Finsler metric induced by the resource constraint~\eqref{eq: resource_norm} proves challenging and one may resort to simpler lower bounds when tackling general situations on multi-level systems (or even on single qubit) and non-unital dynamics \cite{usinprepquanta}. But remarkably, the case of \textit{unital} dynamics on the qubit can be solved exactly.

\section{Main results}\label{sec: unital}

In Theorem \ref{th: Optimal_Lindblad_unital}, we first characterize the unital generator that moves a given state $\rho$ with a desired velocity $v$ while making a minimal expenditure of the operational resource \eqref{eq: resource_norm}. From these, we extract the induced Finsler time metric (Theorem \ref{th: Finsler_metric_unital}), which we then use to derive the geodesics and convertibility criteria (Theorem \ref{th: convertibility_unital}).

\begin{theorem}[Optimal unital generators]\label{th: Optimal_Lindblad_unital}
    Consider a qubit state $\rho = \omega + \frac{1}{2}z\sigma_z\equiv [0,0,z]^T$ and a tangent velocity $v\equiv[\mathrm{v}\sin(\psi),0,-\mathrm{v}\cos(\psi)]^T$ with $\psi\in(-\pi/2,\pi/2)$. Define also $\psi_\tx{max}:=\arctan{\left(\frac{1-\alpha}{2\alpha}\right)}$. Under the norm (\ref{eq: resource_norm}), the smallest unital generator satisfying $\mc{L}(\rho)=v$ is
    \begin{enumerate}
        \item If $\psi=\pm \pi/2$, it is $\mc{L}_H$ where
        \begin{equation}\label{eq: optimal_unital_H}
            H=\frac{\mathrm{v}}{2z}\tx{sgn(\psi)} \sigma_y.
        \end{equation}

        \item If $\psi \in [-\psi_\tx{max}, \psi_\tx{max}]$, it is $\mc{L}_K$ where
        \begin{equation}\label{eq: optimal_unital_K}
            K=\frac{\mathrm{v}}{z\cos\psi}
            \begin{bmatrix}
                \cos^2\psi & . & \cos\psi\sin\psi\\
                . & . & .\\
                \cos\psi\sin\psi & . & \sin^2\psi
            \end{bmatrix}.
        \end{equation}

        \item If $\psi\in (-\pi/2,-\psi_\tx{max})$ or $\psi\in (\psi_\tx{max},\pi/2)$, it is $\mc{L}_H + \mc{L}_K$ where
        \begin{align}\label{eq: optimal_unital_mixed1}
            H &= \frac{(\tan|\psi|-\tan\psi_\tx{max})\mathrm{v}\cos\psi}{2z}\tx{sgn}(\psi)\sigma_y,\\
            K &= \frac{\mathrm{v}\cos\psi}{z\cos^2\psi_\tx{max}}\!\!
            \begin{bmatrix}
                \cos^2\psi_\tx{max} \!\!\!\! & \!\!\!\!. \!\!\!\!& \cos\psi_\tx{max}\sin\psi_\tx{max}\\
                \!\!\!\!.\!\!\!\! & \!\!\!\!. \!\!\!\!& \!\!\!\!.\!\!\!\!\\ \label{eq: optimal_unital_mixed2}
                \cos\psi_\tx{max}\sin\psi_\tx{max} \!\!\!\!& . \!\!\!\!& \!\!\!\!\sin^2\psi_\tx{max}
            \end{bmatrix}.
        \end{align}
    \end{enumerate}
\end{theorem}

\noindent For the proof, see Appendix \ref{pr: Optimal_Lindblad_unital}.

\

For arbitrary $\rho,v$ (satisfying $\tra{\rho v}\leq 0$) there always exists a unitary $U$ such that $U\rho U^\dg,UvU^\dg$ are oriented as above. Then, if the minimal generator in $\mk{unit}(U\rho U^\dg,U v U^\dg)$ has Hamiltonian $H$ and/or Kossakowski matrix $K$, the minimum of $\mk{unit}(\rho,v)$ has Hamiltonian $U^\dg H U$ and/or Kossakowski matrix $O^TKO$, where $O_{ij}=\tra{U\sigma_iU^\dg\sigma_j}$. Note that in all cases the optimal dissipator has a rank-1 Kossakowski matrix, i.e. it can be described with a \textit{single} jump operator:
\begin{equation}
    \mc{L}_K \sim L \cdot L^\dg - \frac{1}{2}\{L^\dg L,\cdot\} \ \tx{ with} \ L = \cos\psi \, \sigma_x + \sin\psi \, \sigma_z
\end{equation}

\

Having characterized the minimal generators that realize a given tangent velocity $v$, we now follow Theorem \ref{th: Finsler_time_metric} to obtain the Finsler metric $F(\rho,v)$.

\begin{theorem}[Geometry of unital qubit dynamics]\label{th: Finsler_metric_unital}
    The Finsler metric on the Bloch ball induced by unital dynamics bounded in the resource \eqref{eq: resource_norm} acts on a given $\rho \in \Omega_3$ and tangent vector $v\in T_\rho\Omega_3$ as
    \begin{equation}\label{eq: Finsler_metric_unital}
    F(\rho,v) =
    \begin{cases}
        \frac{1}{1-\alpha}\frac{\mathrm{v}_r^2 \, + \, \mathrm{v}_\perp^2}{r|\mathrm{v}_r|} & \!\!\!\!\tx{ if } \ 0\leq \frac{\mathrm{v}_\perp}{-\mathrm{v}_r} \leq \frac{1-\alpha}{2\alpha},\\
        
        \frac{4\alpha^2 - (1-\alpha)^2}{4\alpha^2(1-\alpha)}\frac{|\mathrm{v}_r|}{r} + \frac{1}{\alpha}\frac{\mathrm{v}_\perp}{r} & \!\!\!\!\tx{ if } \  \frac{1-\alpha}{2\alpha} \leq \frac{\mathrm{v}_\perp}{-\mathrm{v}_r} \leq \infty,\\
        
        \infty & \!\!\!\!\tx{ if } \ \mathrm{v}_r >0,
    \end{cases}
    \end{equation}
    where $r:=\sqrt{2\tra{\rho^2}-1}$, $\mathrm{v}_r:= \tra{vu_r}$ and $\mathrm{v}_\perp := \sqrt{2\tra{v^2} - \mathrm{v}_r^2}$ are, respectively, the radial coordinate and the radial and tangential speeds; obtained through projection of $v$ onto the locally radial direction $u_r:=\sqrt{2}(\rho-\omega)/\sqrt{\tra{(\rho-\omega)^2}}$.
\end{theorem}

\noindent For the proof see Appendix \ref{pr: Finsler_metric_unital}.



\





\begin{figure}\label{fig: TS}
    \centering
    \includegraphics[width=\linewidth]{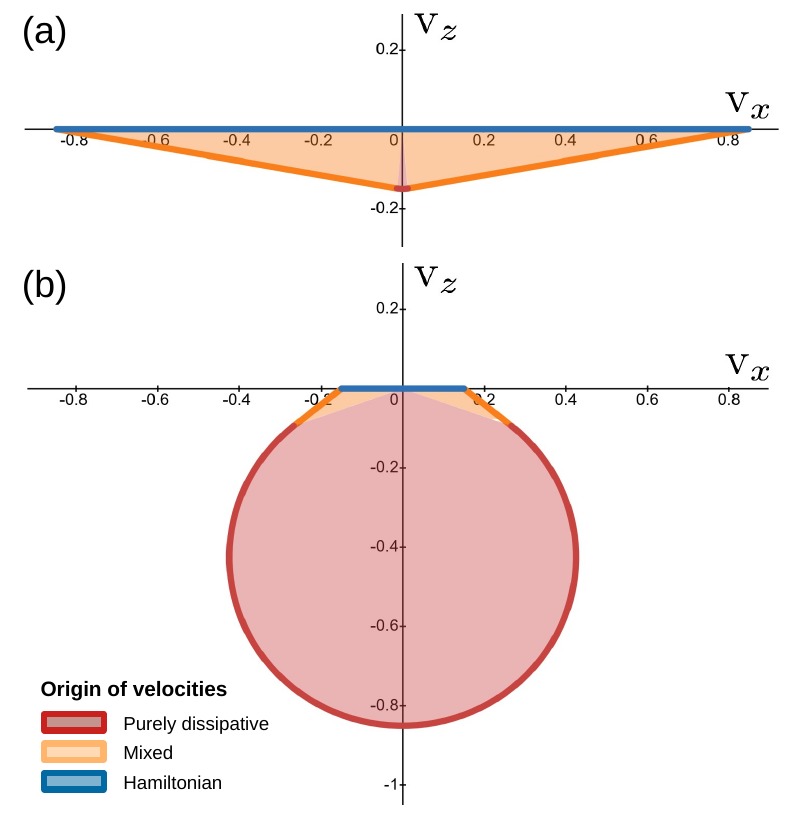}
    \caption{Unit ball of the Finsler time-metric at a state $\rho$ with Bloch vector $[0,0,1]^T$. It corresponds to the set of fastest instantaneous velocities achievable at $\rho$ by the action of unital generators, bounded in the generalized resource measure \eqref{eq: resource_norm}. Observe that, since unital dynamics contract towards $\omega=\mathbb{I}/2$, no velocity with $\mathrm{v}_z>0$ is achievable with finite resources. Extremal velocities given by dissipative, mixed and Hamiltonian generators are shown, respectively, in red, yellow and blue. In panel (a), $\alpha=0.85$ and coherent evolution appears more affordable than dissipative contribution. Panel (b) has $\alpha = 0.15$, and the opposite happens.}
    \label{fig:placeholder}
\end{figure}

In Figure \ref{fig: TS} we display the unit ball, or \textit{indicatrix}, of the Finsler metric \eqref{eq: Finsler_metric_unital}. Notably, the piece of the Finsler metric that acts on the central domain is a Kropina metric \cite{kropina1961projective}. In the following we will investigate the geometry of $F$, as the time-optimal trajectories will correspond to its geodesics.

\subsection{Convertibility criteria}

It is well known that under a unital map, the output always majorizes the input \cite{Uhlmann1977}. A direct consequence is that, when restricting ourselves to such dynamics, an initial state $\rho$ cannot ever be converted into a target $\sigma$ with greater purity. On the other hand, when $\tra{\sigma^2}\leq \tra{\rho^2}$, the type of generator effecting the conversion task in a time-optimal way will depend on their relative position as follows.

\begin{theorem}[Convertibility criteria]\label{th: convertibility_unital}
    Without loss of generality, consider qubit states $\rho\equiv[0,0,r_0]^T$ and $\sigma\equiv[r_T\sin\theta,0,r_T\cos\theta]^T$ with $\theta\in [-\pi,\pi)$.
\begin{enumerate}
    \item If
    \begin{equation}
        r_T = r_0,
    \end{equation}
    then $\rho$ is optimally converted into $\sigma$ through the norm-one Hamiltonian generator $\mc{L}_H$ with $H=\frac{\alpha}{2}(\mathbb{I} +\tx{sgn}(\theta)\sigma_y)$, in a time
    \begin{equation}\label{eq: T_ham}
        T(\rho,\sigma) = \frac{|\theta|}{\alpha},
    \end{equation}
    
    \item If
    \begin{equation}
        r_T \leq r_0 \ e^{-\cot(\psi_\tx{max})|\theta|},
    \end{equation}
    then $\rho$ is optimally converted into $\sigma$ through the norm-one purely dissipative generator $\mc{L}_K$ with the time-dependent Kossakowski matrix
    \begin{equation}
        K_t=(1-\alpha)
        \begin{bmatrix}
            \cos^2\psi_t & . & \sin\psi_t\cos\psi_t\\
            . & . & . \\
            \sin\psi_t\cos\psi_t & . & \sin^2\psi_t
        \end{bmatrix},
    \end{equation}
    where $\psi_t = \psi_0 + t(1-\alpha)\sin\psi_0\cos\psi_0$ and $\psi_0=\tx{arctan}\left(\theta/\log(r_0/r_T)\right)$, in a time
    \begin{equation}\label{eq: T_diss}
        T(\rho,\sigma) = \frac{1}{1-\alpha}\left(\log(r_0/r_T) + \frac{\theta^2}{\log(r_0/r_T)}\right).
    \end{equation}
    
    \item If
    \begin{equation}
       r_0 e^{-\cot(\psi_\tx{max})|\theta|} < r_T < r_0,
    \end{equation}
   then $\rho$ is optimally converted into $\sigma$ via the norm-one, mixed generator $\mc{L} = \lambda\mc{L}_H + (1-\lambda)\mc{L}_K$, where
   \begin{eqnarray}
       &H =\frac{\alpha}{2}\tx{sgn}(\theta)\sigma_y\\
       &K_t =(1-\alpha)
        \begin{bmatrix}
            \cos^2\psi_t & . & \sin\psi_t\cos\psi_t\\
            . & . & . \\
            \sin\psi_t\cos\psi_t & . & \sin^2\psi_t
        \end{bmatrix},
   \end{eqnarray}
   
   with $\psi_t=\psi_\tx{max} + t(1-\alpha)\sin\psi_\tx{max}\cos\psi_\tx{max} $ and the mixing parameter
   \begin{equation}\label{eq: lambda_mixed}
       \lambda = \frac{\dfrac{|\theta|}{\log(r_0/r_T)}-\dfrac{1-\alpha}{2\alpha}}{\dfrac{|\theta|}{\log(r_0/r_T)}+\dfrac{3\alpha^2+2\alpha-1}{4\alpha(1-\alpha)}}
   \end{equation}
   The conversion is done in a time
    \begin{equation}\label{eq: T_mix}
        T(\rho,\sigma) = \frac{|\theta|}{\alpha} + \frac{3\alpha^2+2\alpha-1}{4\alpha^2(1-\alpha)}\log(r_0/r_T).
    \end{equation}
\end{enumerate}
\end{theorem}

\noindent For the proof see Appendix \ref{pr: convertibility_unital}.

\begin{figure}[h!]
    \centering
    \includegraphics[width=\linewidth]{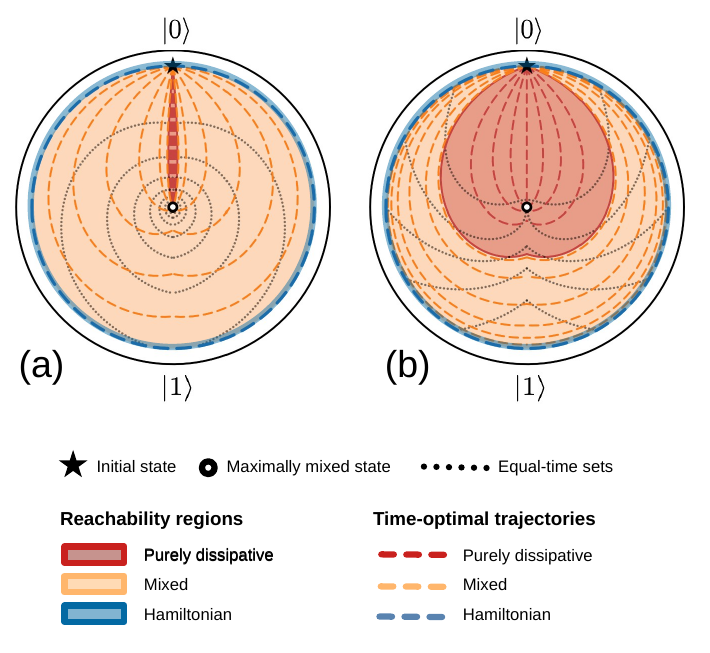}
    \caption{Cross sections of the Bloch ball showing the sets of states optimally reached via purely dissipative dynamics (red), mixed dynamics (yellow) and Hamiltonian dynamics (blue) from an initial one (star) with $r_0=0.9$. Each black dotted line indicates sets of states that are reached at an equal time. In panel $(a)$ we consider $\alpha=0.85$, enhancing dissipative contribution, while on panel $(b)$ we choose $\alpha=0.15$, favoring Hamiltonian dynamics.}
    \label{fig:reachability_classes}
\end{figure}


    

    

    

\subsection{Optimal resource usage}

We now discuss the optimal resource usage to convert states via time-dependent unital Lindblad dynamics. We provide a fully analytical assessment of resource costs. \\

\noindent\textbf{Hamiltonian-reachable states}.~Assume that the initial and target states ($\rho\equiv [0,0,r_0]^T$ and $\sigma\equiv [r_T\sin\theta,0,r_T\cos\theta]^T$, respectively) have $r_T=r_0$, i.e. are optimally convertible through Hamiltonian generators
. From \eqref{eq: T_ham}, we know the minimal reachability time in the \textit{unit-norm} scenario. Hence, the resources spent in the \textit{unit-time} process are
\begin{equation}
    \begin{cases}
        \ms{Ham} = T(\rho,\sigma) = |\theta|/\alpha,\\
        \ms{Diss} = 0.
    \end{cases}
\end{equation}

\

\noindent\textbf{Dissipative-reachable states.}~If the target state now has $r_T\leq r_0e^{-\cot(\psi_\tx{max})|\theta|}$ -- the optimal trajectory that reaches it from $\rho$ is dissipative driven -- we read from \eqref{eq: T_diss} the \textit{unit-norm} reachability time. Thus, the resources spent in the \textit{unit-time} process are
\begin{equation}
    \begin{cases}
        \ms{Ham} = 0,\\
        \ms{Diss} = T(\rho,\sigma) = \frac{1}{1-\alpha}\left(\log(r_0/r_T) + \frac{\theta^2}{\log(r_0/r_T)}\right).
    \end{cases}
\end{equation}

\

\noindent\textbf{Mixed-reachable states.}~If the target state falls in the mixed-reachable region ($r_0 e^{-\cot(\psi_\tx{max})|\theta|} <r_T<r_0$), it is reached from $\rho$ via a mixed, \textit{unit-norm} Lindbladian $\mc{L} = \lambda \mc{L}_{H} + (1-\lambda)\mc{L}_{K}$, in the time specified in \eqref{eq: T_mix}. Then, the resources spent in the \textit{unit-time} process are
\begin{equation}
    \begin{cases}
        \ms{Ham}  = \lambda T(\rho,\sigma) = \frac{\lambda|\theta|}{(1-\lambda)(1-\alpha)\cos\psi_\tx{max}\sin\psi_\tx{max} + \lambda\alpha},\\
        \ms{Diss} = (1-\lambda)T(\rho,\sigma)=\frac{(1-\lambda)|\theta|}{(1-\lambda)(1-\alpha)\cos\psi_\tx{max}\sin\psi_\tx{max} + \lambda\alpha},
    \end{cases}
\end{equation}
where the mixing parameter $\lambda$ is fixed by the initial and target states, as \eqref{eq: lambda_mixed} shows.

\

\begin{figure}[h]
    \centering
    \includegraphics[width=1\linewidth]{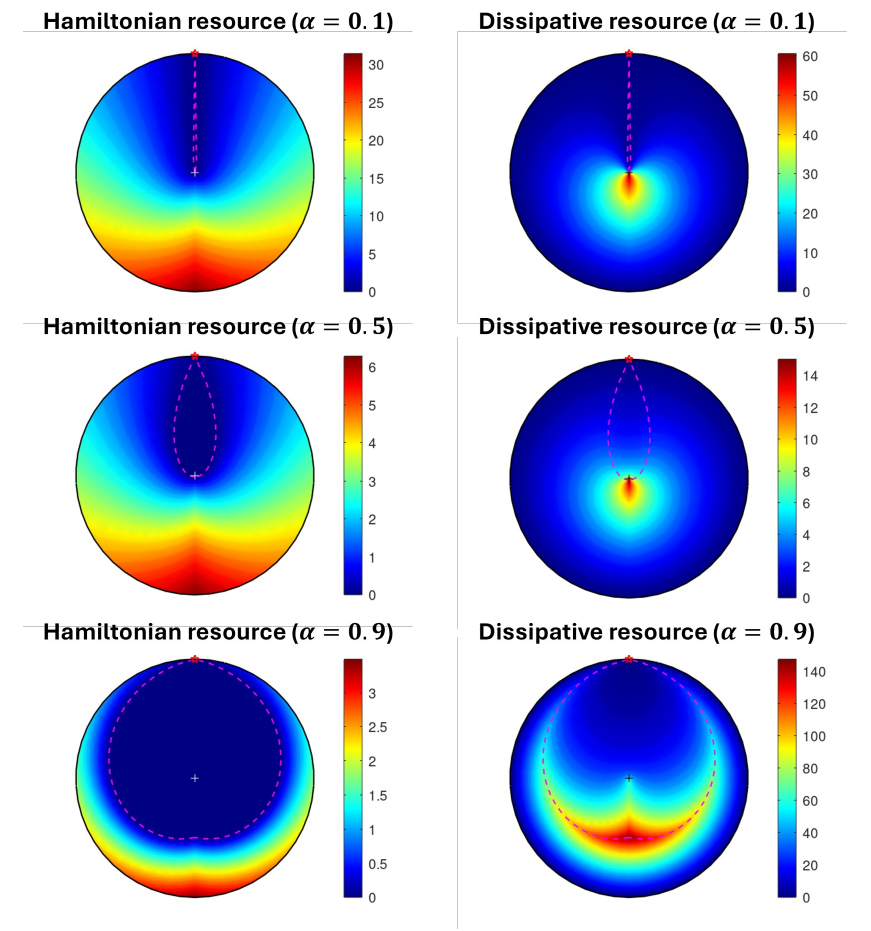}
    \caption{Cross sections of the Bloch ball showing the minimal amounts of hamiltonian resource $\ms{Ham}$ (left column) and dissipative resource $\ms{Diss}$ (right column) required to reach different states from an initial one (red star). These are studied for $\alpha=0.1$ (top row), $\alpha=0.5$ (center row) and $\alpha=0.9$ (bottom), favoring different balances between Hamiltonian and dissipative contributions. The pink dashed line delimits the purely dissipative region.}
    \label{fig:unital_resources_plot}
\end{figure}

See Figure~\ref{fig:unital_resources_plot} for an illustration of the resource costs for different values of $\alpha$ favoring different kinds of dynamics.

\section{Conclusions}\label{sec:conclus}

In this work we have provided exact convertibility strategies for a qubit under unital dynamics bounded in a family of generalized resources that take into account both the Hamiltonian contribution and the dissipative driving due to the environment, with tunable relative importance. This is to be contrasted with the usual situation in Quantum Speed Limits, where bounds to state-dependent quantities are usually employed to constrain the speed of evolution. The minimum reachability time between states becomes a quasi-distance, naturally capturing the irreversibility of Lindblad dynamics, and the fact that it has an infinitesimal Finsler metric allowed a geometric approach to the problem, with geodesic curves corresponding to the trajectories under the optimal conversion strategies.

\

More precisely, we obtained the precise form of the bounded generator that takes a given initial state to some target in the smallest possible time, whenever the target is reachable at all. According to the nature of this optimal generator, we observed the partition of the Bloch ball into purely dissipative-reachable, mixed-reachable and Hamiltonian-reachable regions of target states. The exact minimum time $T(\rho,\sigma)$ was also found, as well as a separate assessment of the hamiltonian and dissipative resources required to perform a given conversion in unit time.

\

Notably, the fact that Lindbladians bounded in a state-independent norm on the generator lead to minimum reachability times described by a quasi-distance with underlying Finsler structure is not particular of unital dynamics or qubit systems (in fact an equivalent question can be posed for classical Markov dynamics, see \cite{UsInPrep_class,Gu2023SpeedLimit}). 
However, the success in obtaining the exact Finsler metric and quasi-distance for the qubit was in part due to the symmetries of the Bloch ball, and the highly non-trivial geometry of the quantum state spaces of larger systems makes the analogous exact characterization extremely complicated. In the companion paper \cite{usinprepquanta}, we address the question for arbitrary dimensions and non-unital dynamics. The obtained Finsler metrics and time-quasi-distances are not the exact ones induced by the restricted dynamics, but still provide tight lower bounds and correctly diverge whenever $\tx{rank}(\rho)>\tx{rank}(\sigma)$, thus capturing the ``boundary'' effect that prevents Lindblad dynamics from reducing the rank of an initial state. As future directions, it would be interesting to exploit and generalize the Finslerian approach posing similar questions regarding restricted families of Lindbladians, perhaps motivated by phenomenological models.

\begin{acknowledgments}
The author acknowledges financial support by the European Union under ERC Advanced Grant TAtypic, Project No. 101142236. The author acknowledges constructive conversations with Guillem Müller-Rigat and Karol \.Zyczkowski. 
\end{acknowledgments}

\appendix

\section{Proofs}

\noindent\textbf{$T(\cdot,\cdot)$, as defined in \eqref{eq: T_min_time}, is a quasi-distance}

\begin{proof}\label{pr: T_quasidistance}
    The positivity and point-distinguishability conditions follow easily from the definition \eqref{eq: T_min_time} of $T$. In addition, it has to obey the triangular inequality, as if not, the time dependent generators first leading from the initial $\rho$ to the intermediate $\xi$ and latter to $\sigma$, when concatenated, would constitute a time dependent family leading from $\rho$ to $\sigma$ in a time smaller than $T(\rho,\sigma)$, contradicting the minimization in (\ref{eq: T_min_time}).
\end{proof}

\noindent \textbf{Theorem \ref{th: Finsler_time_metric}}

\begin{proof}\label{pr: Finsler_time_metric}
        We fist establish that $F(\rho,v)$ is a $C^0$-Finsler metric, i.e. an asymmetric norm on the tangent space of $\rho$ and continuous in $v,\rho$. Indeed, take a fixed $\rho$ and consider the nearby state $\rho+hv$ for some small $h>0$ and a traceless hermitian $v$. In the limit,
    \begin{align}
        \lim_{h\ra 0^+}\frac{T(\rho,\rho+hv)}{h} &= \min_\mc{L} \lambda~\tx{ s.t. } \ v=\mc{L}(\rho) \ \tx{ with } \ \|\mc{L}\|\leq \lambda\nonumber\\ &= \!\!\!\! \min_{\mk{quant}(\rho,v)} \!\! \|\mc{L}\| = F(\rho,v).
    \end{align}
    The recovery of $F$ from the infinitesimal behavior of a quasi-distance ensures that $F(\rho,\cdot)$ is an (asymmetric) norm on the tangent space of $\rho$: positivity of $F$ follows from the positivity of $T$, $F(\rho,\alpha v) = \alpha F(\rho,v)$ for $\alpha>0$ can be seen from $h\mapsto h/\alpha$ in the above limit, and $F(\rho,v+w)\leq F(\rho,v)+F(\rho,w)$ follows from $T$ satisfying the triangle inequality. Continuity on $\rho$ can also be established (see Theorem 5 in \cite{UsInPrep_class} for details). Finally, the fact that any curve can be implemented through a suitable time-dependent Lindbladian allows to conclude that the geodesic quasi-distance of $F$ -- the infimum over $F$-lengths of curves joining endpoints $\rho,\sigma$ -- is the time quasi-distance $T(\rho,\sigma)$,
    \begin{align}
        d_F(\rho,\sigma) &= \inf_{\gamma} \ t \ \tx{s.t.} \ \begin{cases}
            \gamma(0)=\rho\\
            \gamma(t)=\sigma\\
            \gamma \ \tx{ is \ arclength \ parameterized}
        \end{cases}\\
        &= \inf_{\substack{\gamma \\ F(\gamma(s),\dot\gamma(s))=1}} \begin{cases}
            \gamma(0)=\rho\\
            \gamma(t)=\sigma
        \end{cases}\\
        &= \inf_{\substack{\gamma \\ F(\gamma(s),\dot\gamma(s))\leq 1}} \begin{cases}
            \gamma(0)=\rho\\
            \gamma(t)=\sigma
        \end{cases}\\
        &=\inf_{\substack{\mc{L}_s \tx{unital}\\\|\mc{L}_s\|\leq 1}} \ t \ \tx{s.t.} \ \sigma = \mc{T}e^{\int_0^t\mc{L_s}ds}\rho = T(\rho,\sigma),
    \end{align}
    where the last equality follows from the definition $F(\rho,v):=\inf_{\substack{\mc{L} \, \tx{unital}\\ \mc{L}(\rho)=v}}\|\mc{L}\|$.
\end{proof}

\noindent\textbf{Theorem \ref{th: Optimal_Lindblad_unital}}

\begin{proof}\label{pr: Optimal_Lindblad_unital}
    In the Bloch representation, the condition $\mc{L}(\rho) = v$ becomes
    \begin{eqnarray}
        \vec{v} = \vec{h}\times \vec{r} + (K-\tra{K}\mathbb{I})\vec{r}
    \end{eqnarray}
    denoting as $\vec{v},\vec{r},\vec{h}$ the Bloch representations of $v,\rho,H$, respectively. Thanks of the symmetries of the Bloch ball, one can choose $\vec{r}=[0,0,z]^T$ and $\vec{v}=[\mathrm{v}\sin\psi,0,-\mathrm{v}\cos\psi]^T$. The most general unital generator whose action on $\vec{r}$ is restricted to the $xz$-plane has Kossakowski matrix
    \begin{equation}
        K=
        \begin{bmatrix}
            K_{11} & K_{12} & K_{13}\\
            K_{12} & K_{22} & . \\
            K_{13} & . & K_{33}
        \end{bmatrix}
    \end{equation}
    and Hamiltonian $\vec{h}\equiv[h_1,h_2,0]^T$. We must find the choice of $\vec{h},K$ that minimizes the generalized resource cost $\|\mc{L}\|_\alpha = |\vec{h}|/\alpha + \tra{K}/(1-\alpha)$ while satisfying $\mc{L}(\rho)=v$. On the $xz$-components, the condition reads
    \begin{eqnarray}\label{eq: Bloch L*rho=v}
        \begin{cases}
            \mathrm{v}\sin\psi = h_2 z - K_{13}z,\\
            \mathrm{v}\cos\psi = (K_{11}+K_{22})z.\\
        \end{cases}
    \end{eqnarray}
    Since neither $h_1$ nor $K_{12}$ participate, and do not contribute to the cost of the generator, the minimizer will have them null ($K_{12}=0$ does not endanger the non-negativity of $K$). The positivity conditions on $K$ read now $K_{11}K_{33}\geq K_{13}^2$ and $K_{22}\geq 0$. Since $K_{33}$ also does not appear directly on \eqref{eq: Bloch L*rho=v}, its smallest value allowed by $K\geq 0$ makes the $xz$-block rank-1: $K_{13}=ab$, $K_{11}=a^2$, $K_{33}=b^2$. Solving for $K$ we obtain,
    \begin{eqnarray}
        K =
        \begin{bmatrix}
            \frac{\mathrm{v}\cos\psi}{z} - K_{22} & . & h_2-\frac{\mathrm{v}\sin\psi}{z}\\
            . & K_{22} & . \\
            h_2-\frac{\mathrm{v}\sin\psi}{z} & . & \frac{(h_2z - \mathrm{v}\sin\psi)^2}{z\, \mathrm{v}\cos\psi-z^2K_{22}}
        \end{bmatrix}
    \end{eqnarray}
    in terms of the given $\vec{r},\vec{v}$ and the only degrees of freedom left $K_{22},h_2$. It is easy to see that $\tra{K}$ is minimal when $K_{22}=0$ and then, as a function of $h_2$ alone, the cost $\|\mc{L}\|_\alpha$ is
    \begin{eqnarray}\label{eq: resource_Bloch}
        \|\mc{L}\|_\alpha = \frac{|h_2|}{\alpha} + \frac{(h_2z-\mathrm{v}\sin\psi)^2}{(1-\alpha)z \, \mathrm{v}\cos\psi}  + \frac{\mathrm{v}\cos\psi}{(1-\alpha)z}.
    \end{eqnarray}
    The optimal Hamiltonian contribution $h_2$ will depend on the value of $\psi$ -- the direction of the considered tangent velocity -- and we distinguish three regimes.
    \begin{enumerate}
        \item (Velocities due to Hamiltonian generators). 
        If $\psi=\pm \pi/2$, the minimum of \eqref{eq: resource_Bloch} is attained for $h_2=\pm \mathrm{v}/z$. Thus, velocities $v\equiv[\pm\mathrm{v},0,0]^T$ are achieved from $\rho\equiv[0,0,z]^T$ with minimum cost by Hamiltonian generators $\mc{L}=\mc{L}_H$ with
        \begin{equation}\label{eq: scaled_H_unital}
            H=\pm\frac{\mathrm{v}}{2z}\sigma_y.
        \end{equation}

        \item (Velocities due to purely dissipative generators). Define the threshold angle $\psi_\tx{max}:=\arctan((1-\alpha)/2\alpha)$. For any $\psi\in[-\psi_\tx{max},\psi_\tx{max}]$, \eqref{eq: resource_Bloch} attains its minimum value when $h_2=0$. Hence, velocities $v\equiv [\mathrm{v}\sin\psi,0,-\mathrm{v}\cos\psi]^T$ with $\psi\in[-\psi_\tx{max},\psi_\tx{max}]$ are achieved from $\rho\equiv [0,0,z]^T$ with minimum cost by purely dissipative generators $\mc{L}=\mc{L}_K$ with
        \begin{equation}\label{eq: scaled_K_unital}
            K=\frac{\mathrm{v}}{z\cos\psi}
        \begin{bmatrix}
            \cos^2\psi & . & \sin\psi\cos\psi\\
            . & . & .\\
            \sin\psi\cos\psi & . & \sin^2\psi\\
        \end{bmatrix}.
        \end{equation}

        \item (Velocities due to mixed generators). If $\psi_\tx{max}<|\psi|<\pi/2$, the minimum of \eqref{eq: resource_Bloch} is attained for $h_2 = \frac{\mathrm{v}\cos\psi}{z}(\tan|\psi|-\tan\psi_\tx{max})$. Then, velocities $v\equiv [\mathrm{v}\sin\psi,0,-\mathrm{v}\cos\psi]^T$ with $\psi_\tx{max}<|\psi|<\pi/2$ are achieved from $\rho\equiv [0,0,z]^T$ with minimum cost mixed dissipative generators $\mc{L}=\mc{L}_H+\mc{L}_K$ with
        \begin{align}\label{eq: optimal_unital_mixed1}
            H &= \frac{(\tan|\psi|-\tan\psi_\tx{max})\mathrm{v}\cos\psi}{2z}\tx{sgn}(\psi)\sigma_y\\
            K &= \frac{\mathrm{v}\cos\psi}{z\cos\psi^2_\tx{max}}\!\!
            \begin{bmatrix}
                \cos^2\psi_\tx{max} \!\!\!\! & \!\!\!\!. \!\!\!\!& \cos\psi_\tx{max}\sin\psi_\tx{max}\\
                \!\!\!\!.\!\!\!\! & \!\!\!\!. \!\!\!\!& \!\!\!\!.\!\!\!\!\\ \label{eq: optimal_unital_mixed2}
                \cos\psi_\tx{max}\sin\psi_\tx{max} \!\!\!\!& . \!\!\!\!& \!\!\!\!\sin^2\psi_\tx{max}
            \end{bmatrix}
        \end{align}
    \end{enumerate}
\end{proof}

\newpage

\noindent\textbf{Theorem \ref{th: Finsler_metric_unital}}

\begin{proof}\label{pr: Finsler_metric_unital}
    First, consider $\rho\equiv[0,0,z]^T$ and $v\equiv[\mathrm{v}_x,0,\mathrm{v}_z]^T$ ($\mathrm{v}_z\leq0$). Since, according to Theorem \ref{th: Optimal_Lindblad_unital}, the nature of the minimal generator pushing $\rho$ along $v$ will depend on the orientation of $v$ relative to the threshold $\psi_\tx{max}$, we expect a piecewise expression for $F(\rho,v) = \min_{\substack{ \mc{L} \ \tx{unital} \\ \mc{L}(\rho)=v}}\|\mc{L}\|_\alpha$.
    \begin{enumerate}
        \item If $v_z>0$, no unital Lindbladian realizes $\mc{L}(\rho)=v$, so we set $F(\rho,v)=\infty$ and in the following consider $v_z\leq 0$.
    
        \item If $\tan \left|\mathrm{v}_x/\mathrm{v}_z\right| \leq (1-\alpha)/2\alpha$, then $F(\rho,v)$ is the norm of the dissipative Lindbladian in \eqref{eq: optimal_unital_K},
        \begin{equation}
            F(\rho,v) = \frac{\mathrm{v}_x^2 + \mathrm{v}_z^2}{-(1-\alpha)z\mathrm{v}_z}
        \end{equation}

        \item If $\mathrm{v}_z = 0$, then $F(\rho,v)$ is the norm of the hamiltonian Lindbladian in \eqref{eq: optimal_unital_H},
        \begin{equation}
            F(\rho,v) = \frac{|\mathrm{v}_x|}{\alpha z}
        \end{equation}

        \item If $\tan\left|\mathrm{v}_x/\mathrm{v}_z\right| > (1-\alpha)/2\alpha$, then $F(\rho,v)$ is the norm of the mixed Lindbladian detailed in \eqref{eq: optimal_unital_mixed1} and \eqref{eq: optimal_unital_mixed2},
        \begin{equation}
            F(\rho,v) = \frac{|\mathrm{v}_x|}{\alpha z} -\left(\frac{\tan\psi_\tx{max}}{\alpha z} + \frac{1}{(1-\alpha)z\cos^2\psi_\tx{max}}\right)\mathrm{v}_z
        \end{equation}
    \end{enumerate}
    To extend the result to arbitrary $(\rho,v)$ (with $\tra{\rho v}<0$), first note that, in the above expression, we may replace $\mathrm{v}_z,|\mathrm{v}_x|$ and $z$ by the coordinate-free and unitarily-invariant $\mathrm{v}_r:=\tra{vu_r},\mathrm{v}_\perp:=\sqrt{\tra{v^2}-\tra{vu_r}^2}$ and $r:=\sqrt{2\tra{\rho}-1}$, respectively; where $u_r=(\rho-\omega)/\sqrt{\tra{(\rho-\omega)^2}}$ is the locally radial direction. Due to the unitary invariance of the Bloch ball and the norm $\|\cdot\|$, we obtain a form valid for arbitrary $\rho,v$. Substituting also the explicit expression of $\psi_\tx{max}$ in terms of $\alpha$ and simplifying, we arrive at
    \begin{equation}
    F(\rho,v) =
    \begin{cases}
        \frac{1}{1-\alpha}\frac{\mathrm{v}_r^2 \, + \, \mathrm{v}_\perp^2}{r|\mathrm{v}_r|} & \!\!\!\!\tx{ if } \ 0\leq \frac{\mathrm{v}_\perp}{-\mathrm{v}_r} \leq \frac{1-\alpha}{2\alpha},\\
        
        \frac{4\alpha^2 - (1-\alpha)^2}{4\alpha^2(1-\alpha)}\frac{|\mathrm{v}_r|}{r} + \frac{1}{\alpha}\frac{\mathrm{v}_\perp}{r} & \!\!\!\!\tx{ if } \  \frac{1-\alpha}{2\alpha} \leq \frac{\mathrm{v}_\perp}{-\mathrm{v}_r} \leq \infty,\\
        
        \infty & \!\!\!\!\tx{ if } \ \mathrm{v}_r >0.
    \end{cases}
    \end{equation}
\end{proof}

\noindent\textbf{Theorem \ref{th: convertibility_unital}}

\begin{proof}\label{pr: convertibility_unital}
    The content of the Theorem essentially follows from an analysis of the geodesics of the Finsler time-metric, as these represent the time-optimal trajectories between states. For simplicity, we introduce spherical coordinates $(r,\theta,\phi)$, where the $\theta=0$ direction is aligned with the $z$-axis and the $\phi=0,\pi$ plane defined by the $xz$-section. In this coordinates, $F(r,\theta,\phi;\dot r,\dot \theta,\dot \phi)$ becomes
    \begin{equation} 
        \begin{cases}
            \frac{\dot r^2 + r^2(\dot\theta^2 + \sin^2(\theta)\dot\phi^2)}{-(1-\alpha) r\dot r} & \!\!\!\!\tx{ if } \ 0\leq \frac{\mathrm{v}_\perp}{-\mathrm{v}_r} \leq \frac{1-\alpha}{2\alpha},\\
            -\frac{\dot r}{r}\frac{4\alpha^2 - (1-\alpha)^2}{4\alpha^2(1-\alpha)} + \frac{\sqrt{\dot\theta^2 + \sin^2(\theta)\dot\phi^2}}{\alpha} & \!\!\!\!\tx{ if } \  \frac{1-\alpha}{2\alpha} \leq \frac{\mathrm{v}_\perp}{-\mathrm{v}_r} \leq \infty,\\

            \infty &\!\!\!\!\tx{if} \ \mathrm{v}_r>0,
        \end{cases}
    \end{equation}
    where now $\mathrm{v}_r=\dot r$ and $\mathrm{v}_\perp=r\sqrt{\dot\theta^2+\sin^2\theta\dot\phi}$.
    It is easy to see that geodesics always develop on a plane. Consider, for example, a geodesic departing from a point on the $xz$-plane ($\phi=0$) and with initial velocity also on this plane $(\dot\phi=0)$. Then, since $\partial F/\partial \phi=0$, its conjugate momentum $p_\phi = \pd F/\pd\dot \phi = f(r,\theta,\dot r,\dot\theta)\dot\phi$ stays constant along the geodesic, i.e. $\dot\phi$ will remain 0 and, thus, it will not leave the $xz$-plane \footnote{Due to rotational symmetry of $F$, this property holds for geodesics starting in any plane whatsoever.}. As a consequence, there is no loss of generality in just considering the $xz$-restricted metric to derive the geodesics on this plane,
    \begin{equation}
        F(r,\!\theta;\dot r,\!\dot \theta) \!=\! 
        \begin{cases}
            \frac{\dot r^2 + r^2\dot\theta^2}{-(1-\alpha) r\dot r} & \!\!\!\!\tx{ if } \ 0\leq\frac{r|\dot\theta|}{-\dot r}| \leq \frac{1-\alpha}{2\alpha}.\\
            \!\frac{|\dot r|}{r}\frac{4\alpha^2 - (1-\alpha)^2}{4\alpha^2(1-\alpha)} + \frac{|\dot\theta|}{\alpha} & \!\!\!\!\tx{ if } \ \frac{1-\alpha}{2\alpha} \leq\frac{r|\dot\theta|}{-\dot r}| \leq \infty.\\
            \infty & \!\!\!\!\tx{if} \ \dot r>0.
        \end{cases}
    \end{equation}
    

    \
    
    \noindent\textbf{Dissipative-reachable states:}
    
    Consider a geodesic departing from $\rho\equiv [0,0,r_0]^T$ with an initial velocity pointed as $[\sin\psi_0,0,-\cos\psi_0]^T$ such that $\psi_0\in (-\psi_\tx{max},\psi_\tx{max})$
   . Since the metric does not depend explicitly on $\theta$, $J:=\frac{1-\alpha}{2}\frac{\pd F}{\pd \dot\theta} = -\frac{r\dot\theta}{\dot r}$ will conserve its value $\tan\psi_0$ during the evolution and, hence, the geodesic will always be governed by purely dissipative Lindbladians. Imposing also $F(r,\theta;\dot r,\dot \theta)=1$ -- the fastest achievable parameterization with bounded resources -- we get first order equations
    \begin{equation}
        \begin{cases}
            J= -\frac{r\dot\theta}{\dot r} = \tan\psi_0\\
            F=\frac{\dot r^2 + r^2\dot\theta^2}{-(1-\alpha)r\dot r} = 1
        \end{cases} \!\!\!\!\! \then
        \begin{cases}
            \dot \theta = (1-\alpha)\sin\psi_0\cos\psi_0,\\
            \dot r = -(1-\alpha) r \cos^2\psi_0.
        \end{cases}
    \end{equation}
    Their solution gives the time-parameterized form,
    \begin{equation}\label{eq: diss_geodesics}
        \begin{cases}
            r(t) &= r_0 e^{-(1-\alpha)\cos^2(\psi_0)t},\\
            \theta(t) &= (1-\alpha)\cos(\psi_0)\sin(\psi_0)t,
        \end{cases}
    \end{equation}
    or, back in terms of states,
    \begin{eqnarray}
        \begin{cases}
            \rho(t) = U_t\left(\omega + \frac{1}{2}r(t)\sigma_z\right)U^\dg_t \ \tx{ with } \ U_t=e^{i\sigma_y\theta(t)/2},\\
            \dot\rho(t) = U_t\left(\frac{1}{2}r(t)\dot \theta(t)\sigma_x + \frac{1}{2}\dot r(t)\sigma_z\right)U^\dg_t.
        \end{cases}
    \end{eqnarray}
    Up to the unitary $U_t$, the pairs $(\rho_t,\dot\rho_t)$ are oriented as the exemplary case of Theorem \ref{th: Optimal_Lindblad_unital}. Furthermore, $\dot\rho_t = U_t\left(\frac{1}{2}\mathrm{v}\sin\psi_0 - \frac{1}{2}\mathrm{v}\cos\psi_0\right)U_t^\dg$ with $\mathrm{v} = \frac{\dot r_t}{\cos\psi_0}$ and $\psi_0\in(-\psi_\tx{max},\psi_\tx{max})$. Then, Theorem \ref{th: Optimal_Lindblad_unital} assures that the smallest Lindbladian driving the geodesic is purely dissipative with Kossakowski matrix
    \begin{align}
        K_t&=(1-\alpha)O_t\!\!
        \begin{bmatrix}
            \cos^2\psi_0 & . & \sin\psi_0\cos\psi_0\\
            . & . & . \\
            \sin\psi_0\cos\psi_0 & . & \sin^2\psi_0
        \end{bmatrix}\!O_t^T\nonumber\\
        &= (1-\alpha)\!\!
        \begin{bmatrix}
            \cos^2\psi_t & . & \sin\psi_t\cos\psi_t\\
            . & . & . \\
            \sin\psi_t\cos\psi_t & . & \sin^2\psi_t
        \end{bmatrix},
    \end{align}
    where $[O_t]_{ij}:=\tra{U_t\sigma_iU^\dg_t\sigma_j}$ takes into account the changing orientation of the pair $(\rho_t,\dot \rho_t)$ and $\psi_t = \psi_0 + t(1-\alpha)\sin\psi_0\cos\psi_0$. 
    Observe that the geodesic paths \eqref{eq: diss_geodesics} can be put in explicit form as $r(\theta) = r_0e^{-\cot(\psi_0)\theta}$. Hence, the path with $\psi_0\ra\psi_\tx{max}$ defines the boundary of this reachability region, i.e. a target state $\sigma\equiv [r_T\sin\theta,0,r_T\cos\theta]^t$ is optimally reached from $\rho$ through purely dissipative dynamics iff
    \begin{equation}
        r_T \leq r_0e^{-\cot(\psi_\tx{max})\theta}.
    \end{equation}
    Provided this condition is met, the initial direction and the reachability time $T(\rho,\sigma)$ of the appropriate geodesic effecting the conversion must solve
    \begin{equation}
        \begin{cases}
            r_T &= r_0e^{-(1-\alpha)T(\rho,\sigma)\cos^2\psi_0},\\
            \theta &= T(\rho,\sigma)(1-\alpha)\cos\psi_0\sin\psi_0,
        \end{cases}
    \end{equation}
    and so,
    \begin{eqnarray}
        \begin{cases}
            T(\rho,\sigma) &= \frac{1}{1-\alpha}\left(\log(r_0/r_T) + \frac{\theta^2}{\log(r_0/r_T)}\right),\\
            \tan \psi_0 & = \frac{\theta}{\log(r_0/r_T)}.
        \end{cases}
    \end{eqnarray}

    

    \

    \noindent\textbf{Hamiltonian- and~mixed-reachable states:}

    Consider now trajectories departing $\rho$ with velocity pointing as $[\sin\psi_0,0,-\cos\psi_0]^T$ but $\psi_0\in [-\pi/2,-\psi_\tx{max})\cup(\psi_\tx{max},\pi/2]$. Note that, since the relevant pieces of $F$ are one-forms, geodesics do not exist in the proper sense (the metric is indefinite) and one must rather talk about extremal curves, i.e curves defining the boundary of the metric balls. In any case, when traveled at the maximum possible speed, these curves must satisfy the following conditions, easily integrable:    \begin{align}\label{eq: bounds_1-form}
        F=1 &\then \log\left(\frac{r_0}{r(t)}\right) \frac{4\alpha^2-(1-\alpha)^2}{4\alpha^2(1-\alpha)} \mp \frac{\theta(t)-\theta_0}{\alpha}= t,
    \end{align}
    As can be checked, particular examples of extremal trajectories are hamiltonian evolutions due to $H=\pm \frac{\alpha}{2}\sigma_y$, as well as the limiting case of purely dissipative ones -- discussed above -- with maximal deflection $\psi_0=\psi_\tx{max}$. Respectively
    \begin{equation}
        \begin{cases}
            r_{\tx{ham}\pm}(t) &= r_0,\\
            \theta_{\tx{ham}\pm}(t) &=\pm\alpha t,
        \end{cases}
    \end{equation}
    and
    \begin{eqnarray}
        \begin{cases}
            r_{\tx{diss}\pm}(t) &= r_0e^{-(1-\alpha)\cos^2(\psi_\tx{max})t},\\
            \theta_{\tx{diss}\pm}(t) &= (1-\alpha)\sin(\psi_\tx{max})\cos(\psi_\tx{max})t.
        \end{cases}
    \end{eqnarray}
    Furthermore, any other curve defined as
    \begin{equation}\label{eq: mixed_curve}
        \begin{cases}
            r_\pm(t) &:= r_{\tx{ham}\pm}^\lambda(t) \, r_{\tx{diss}\pm}^{1-\lambda}(t)\\
            \theta_\pm(t) &:= \lambda\theta_{\tx{ham}\pm}(t) + (1-\lambda)\theta_{\tx{diss}\pm}(t)
        \end{cases}
        \tx{ with } ~\lambda\in(0,1)
    \end{equation}
    also satisfies the extremality condition \eqref{eq: bounds_1-form}. As physical evolutions, they are implemented by the convex combination $\lambda\mc{L}_H + (1-\lambda)\mc{L}_K$ of, respectively, the generators giving rise to $(r_{\tx{ham}\pm}(t),\theta_{\tx{ham}\pm}(t))$ and $(r_{\tx{diss}\pm}(t),\theta_{\tx{diss}\pm}(t))$. States that are reachable through Hamiltonian dynamics are those with $r_0=r_T$, i.e. $\tra{\rho^2} = \tra{\sigma^2}$, and the minimum time to joint states separated by an angle $\theta$ with norm-one generators is $T(\rho,\sigma) = \theta/\alpha$. The mixed-reachable region is, thus, the remaining reachable states, i.e. those satisfying $r_0>r_T>r_0e^{-\cot(\psi_\tx{max})\theta}$. If a target $\sigma$ satisfies this condition, it can be reached from the initial $\rho$ in a time $T(\rho,\sigma)$ through a curve of the type \eqref{eq: mixed_curve} with a $\lambda$ such that
    \begin{equation}
        \begin{cases}
            r_T=r_0e^{-(1-\lambda)(1-\alpha)\cos^2(\psi_\tx{max})T(\rho,\sigma)},\\
            \theta = \left(\lambda\alpha + (1-\lambda)(1-\alpha)\sin(\psi_\tx{max})\cos(\psi_\tx{max})\right)T(\rho,\sigma).
        \end{cases}
    \end{equation}
    This is satisfied by
    \begin{eqnarray}
        \lambda = \frac{\dfrac{|\theta|}{\log(r_0/r_T)}-\dfrac{1-\alpha}{2\alpha}}{\dfrac{|\theta|}{\log(r_0/r_T)}+\dfrac{3\alpha^2+2\alpha-1}{4\alpha(1-\alpha)}}
    \end{eqnarray}
    leading to
    \begin{eqnarray}
        T(\rho,\sigma) = \frac{|\theta|}{\alpha} + \frac{3\alpha^2+2\alpha-1}{4\alpha^2(1-\alpha)}\log(r_0/r_T).
    \end{eqnarray}
\end{proof}



\newpage

\bibliography{Biblio}

\end{document}